\documentclass[10pt,twocolumn,letterpaper]{article}

\usepackage{cvpr} %
\usepackage[dvipsnames]{xcolor} %

\newcommand{\nf}{N} %
\newcommand{\fidx}{i} %
\newcommand{\kidx}{k} %

\newcommand{\hdr}[1]{\mathbf{H}_{#1}} %
\newcommand{\hdrn}[1]{\bar{\mathbf{H}}_{#1}} %
\newcommand{\peak}{P} %
\newcommand{\aegain}{g} %
\newcommand{\evoff}{v} %
\newcommand{\dgamma}{\gamma_{\mathrm{d}}} %
\newcommand{\ldr}[1]{\mathbf{L}_{#1}} %
\newcommand{\eidx}{e} %
\newcommand{\eidxi}[1]{e_{#1}} %
\newcommand{\peakest}{\hat{\peak}} %

\newcommand{\Cthr}{C^{\pm}} %
\newcommand{\estream}{\mathcal{S}} %
\newcommand{\evrgb}[1]{\tilde{\mathbf{V}}_{#1}} %

\newcommand{\lgamma}{\gamma} %
\newcommand{\lgcode}[1]{\Phi\!\left(#1\right)} %
\newcommand{\lginv}[1]{\Phi^{-1}\!\left(#1\right)} %
\newcommand{\tgt}[1]{\mathbf{X}_{#1}} %

\newcommand{\vaeenc}{\mathcal{E}} %
\newcommand{\vaedec}{\mathcal{D}} %
\newcommand{\lat}{\mathbf{z}} %
\newcommand{\lats}{\lat^{\mathrm{s}}} %
\newcommand{\late}{\lat^{\mathrm{e}}} %
\newcommand{\latev}[1]{\lat^{\mathrm{ev}}_{#1}} %
\newcommand{\lata}{\lat^{\mathrm{a}}} %
\newcommand{\latt}[1]{\lat^{\mathrm{t}}_{#1}} %
\newcommand{\apos}{a} %
\newcommand{\net}{\mathbf{v}_{\theta}} %

\newcommand{\sig}{\sigma} %
\newcommand{\noise}{\boldsymbol{\epsilon}} %
\newcommand{\nsteps}{K} %
\newcommand{\loss}{\mathcal{L}}

\newcommand{\drang}{\Delta\theta} %
\newcommand{\gate}{\boldsymbol{\alpha}} %
\newcommand{\rproj}{\mathbf{W}} %
\newcommand{\sinemb}[1]{\boldsymbol{\psi}\!\left(#1\right)} %
\newcommand{\idxvec}[1]{\mathbf{u}_{#1}} %
\newcommand{\encbit}{\delta} %
\newcommand{\tidx}{r} %
\newcommand{\modbit}{\mu} %

\newcommand{\psnrmu}{PSNR-$\mu$}
\newcommand{\ssimmu}{SSIM-$\mu$}
\newcommand{\mulaw}{\mu} %
\newcommand{\tc}{TC}

\newcommand{\px}{\mathbf{x}} %
\newcommand{\tev}{t} %
\newcommand{\pol}{p} %
\newcommand{\logI}{\ell} %
\newcommand{\lref}{\ell^{\mathrm{ref}}} %

\definecolor{cvprblue}{rgb}{0.21,0.49,0.74}
\usepackage[pagebackref,breaklinks,colorlinks,allcolors=cvprblue]{hyperref}

\def\confName{CVPR}
\def\confYear{2027}

\title{EvECam: Joint Frame Synthesis and Exposure Fusion with Events and Video Diffusion}
\author{
Kevin Tandi$^{1*}$ \quad
Chinmay Talegaonkar$^{1*}$ \quad
David Hinckley$^{2}$ \\
Fynn Reinbacher$^{2}$ \quad
Christopher McKenna$^{2}$ \quad
Nicholas Antipa$^{1}$ \\[2pt]
{\small $^{1}$University of California, San Diego \qquad $^{2}$Creare LLC}
}

\begin{document}
\maketitle
{\renewcommand{\thefootnote}{*}\footnotetext{Joint first authors}}
\begin{abstract}
We present the first video diffusion model (VDM) that reconstructs high dynamic range (HDR) video jointly from sparse, alternating-exposure low dynamic range (LDR) keyframes and the event-camera measurements between them. This capture setup is attractive for applications requiring HDR video acquisition under limited frame rates or communication bandwidth. Existing event-based interpolation methods recover only LDR frames, while HDR video recovery methods either require dense frame observations or struggle to incorporate events effectively due to a lack of generative priors. We address these limitations by fine-tuning a pretrained video diffusion model conditioned on sparse LDR keyframes and intermediate events. We condition the VDM jointly on inputs from both modalities and introduce learned offsets to rotary positional embeddings to encode their modality and exposure. Training with randomized input configurations enables both interpolation and extrapolation, while joint denoising of overlapping windows supports generating long videos. We outperform existing baselines on two public HDR video datasets and demonstrate generalization without additional fine-tuning on real data captured using our custom-built hardware prototype.
\end{abstract}

\begin{figure*}[ht]
    \centering
    \includegraphics[width=\textwidth]{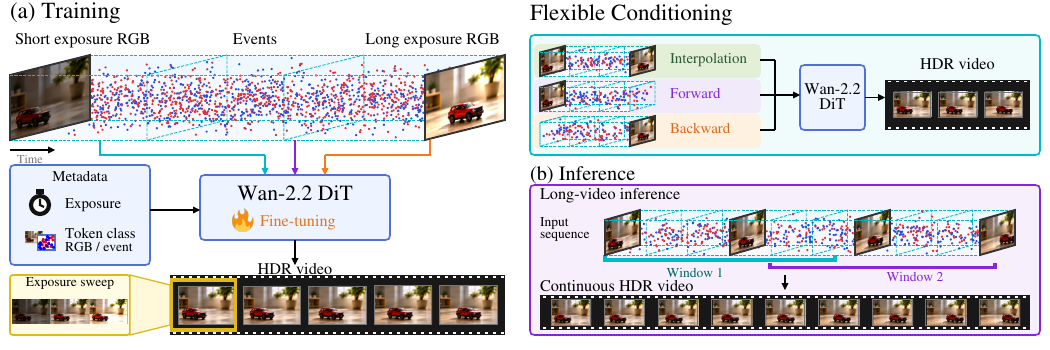}
    \caption{\textbf{EvECam pipeline.} \textbf{(a)}~We fine-tune Wan-2.2 to reconstruct HDR video from a short and a long-exposure LDR frame and the events between them. Additionally, fine-grained metadata is used to augment the different conditioning signals. The output is an HDR video, and our trained model can flexibly handle different configurations of LDR frames and events. \textbf{(b)}~ \textbf{EvECam} reconstructs long videos by combining data from multiple overlapping windows in test time.}
    \label{fig:teaser_figure}
\end{figure*}
\section{Introduction}
\label{sec:intro}
Capturing high-frame-rate high dynamic range (HDR) video is important for cinematography~\cite{froehlich2014hdm, dmlhdr, DehkordiHDRCompression, banitalebi2014quality}, photometric and scientific measurement, and machine perception. However, conventional RGB sensors can only capture a limited dynamic range in a single exposure.
For HDR video capture, the dynamic range of the sensor can be extended by capturing successive frames at variable exposures, recording different parts of the scene dynamic range over time~\cite{myszkowski2008high,kalantari2013patch,kalantari2019alternating}. HDR frames are then reconstructed by combining information from neighboring frames. However, this requires accurate alignment across frames, which becomes challenging under fast motion and can introduce reconstruction artifacts. This approach also limits the effective frame rate of the recovered HDR video. \textit{We aim to recover videos with a dynamic range and frame rates beyond that of the native RGB sensor.}

To achieve this, we augment the sparsely sampled color information from RGB sensors using an event camera. Event cameras capture high-resolution temporal cues by asynchronously measuring per-pixel brightness changes at microsecond resolution, with dynamic range exceeding 120 dB~\cite{lichtsteiner2008dvs,gallego2020event}. While events capture temporal scene variations, they provide limited cues about stationary regions~\cite{rebecq2021e2vid,zou2024eventhdr}.
Variable-exposure RGB frames and events thus provide complementary radiometric and temporal signals, but neither fully determines a complete HDR video.

Fusing these sparse, multimodal measurements into HDR video is an ill-posed problem and thus benefits from strong video priors~\cite{HoVideodiffusionmodels,blattmann2023svd,wan2025}. Indeed, video generative approaches have been applied to related sub-problems: event-guided LDR video interpolation~\cite{chen2025repurposing,zhang2025egvdeventguidedvideodiffusion,lin2026eventdit} and LDR-to-HDR video conversion~\cite{tedla2026sdr2hdr,yu2026diffhdr,logencoding2026}. However, the former typically assumes fixed-exposure RGB keyframes, while the latter requires a densely sampled LDR video. Cascading these approaches, i.e. interpolation followed by HDR conversion, is suboptimal: interpolation cannot fully leverage the radiometric information across exposures, while subsequent HDR conversion operates without access to the original measurements, compounding reconstruction errors.

In this work, we introduce \textbf{EvECam}, a generative framework for reconstructing high-frame-rate HDR video directly from sparse, alternating-exposure RGB keyframes and intermediate event data. We leverage spatio-temporal priors of a pre-trained video diffusion model (VDM) to jointly infer missing frames and recover HDR information from complementary multimodal measurements.

We enable joint conditioning on RGB and event measurements through multimodal-aware rotary positional embeddings (RoPE), allowing the model to leverage events for motion cues and variable-exposure RGB frames for color and radiometric information. Unlike existing generative reconstruction methods~\cite{chen2025repurposing} limited to short clips, EvECam supports long-horizon HDR video reconstruction. Training on diverse temporal orderings of RGB and event tokens enables both interpolation and extrapolation at inference, allowing jointly denoising overlapping windows~\cite{bartal2023multidiffusion} to reduce boundary artifacts.
Our main contributions are:
\begin{itemize}
    \item \textbf{EvECam}, a generative framework for HDR video recovery by jointly conditioning on alternating-exposure RGB keyframes and in-between events.
    \item Multimodal-aware RoPE for jointly conditioning on RGB and event tokens.
    \item A flexible training scheme to support both interpolation and extrapolation, enabling long-horizon video recovery at inference.
    \item State of the art results on two public HDR video datasets and generalization to real data without additional fine-tuning. We evaluate on real data collected through a custom-built hardware prototype.
\end{itemize}

\section{Related Work}
\label{sec:related_work}
Our work overlaps with many computer vision sub-fields: HDR video recovery, event-based vision, and video diffusion models, which are discussed below.
\paragraph{HDR video from alternating exposures.}
HDR images are conventionally obtained by fusing a multi-exposure image stack of a static scene~\cite{debevec1997}. For videos, applying this approach naively leads to motion blur and ghosting artifacts. Kang~\etal~\cite{kang2003hdrvideo} mitigate this by alternating frame-wise exposure and aligning consecutive frames through optical flow. Kalantari~\etal~\cite{kalantari2013patch} improve the temporal consistency of this approach through patch-based synthesis. Subsequent approaches replaced classical parts of these methods with neural networks, such as learned frame alignment methods~\cite{kalantari2019alternating, chen2021deephdrvideo, chung2023lanhdr, xu2024hdrflow,f2hdr2026} in image and feature space~\cite{chen2021deephdrvideo, chung2023lanhdr}, or unified exposure representations~\cite{liao2026lrhdr}. HDR-V-Diff adds a latent diffusion prior to this pipeline~\cite{hdrvdiff2024}. Other methods have also been developed to raise the output frame rate by interpolating the missing exposures~\cite{khan2022deephs}, by exploiting the blur of dual-exposure sensors~\cite{cogalan2023dualexp}, or by synthesizing HDR frames at arbitrary timesteps~\cite{nguyen2025unified}. These methods, however, capture dense frames at (almost) every time step and must infer the motion between differently exposed frames from the frames themselves. We capture only sparse keyframes and infer the motion between them from events.
\paragraph{Event cameras and event-guided HDR.}
Event cameras asynchronously capture per-pixel changes in log intensity with high temporal resolution and dynamic range~\cite{gallego2020event,lichtsteiner2008dvs}. While events alone can reconstruct high-speed HDR video~\cite{rebecq2021e2vid,zou2024eventhdr}, the lack of absolute intensity measurements leads to artifacts, particularly in static regions. Generative priors reduce this ambiguity, \eg EvDiff~\cite{li2026evdiff} reconstructs color video from events with a one-step diffusion model. Event-guided HDR methods instead fuse events with RGB measurements: single LDR frames~\cite{yang2025hdrevdiff}, video sequences~\cite{yang2023hdrevnet}, rolling-shutter images~\cite{lin2023rshdr}, exposure brackets~\cite{guo2024twelvestop,messikommer2022ehdr,shaw2022bracketed}, and spatially varying exposures~\cite{sun2026eventsve}. Diffusion priors have entered this line for single images, reconstructed from one LDR frame~\cite{yang2025hdrevdiff} or from event-aligned exposure brackets~\cite{guo2024twelvestop}, and in concurrent work, HIVE-Diff~\cite{wang2026hivediff} generates HDR video forward in time from a single LDR frame and the events that follow it, without a second keyframe or keyframes at different exposures.

Similar to our work, Samra~\etal~\cite{samra2022hybrid} capture alternating-exposure frames and events, using event-based interpolation to recover missing frames at each exposure before merging them into HDR video, and Chang~\etal~\cite{chang2023spikergb} combine alternating-exposure RGB frames with motion estimates from a spiking camera to reconstruct HDR video at $1000$\, FPS. In contrast, we generate the HDR frames directly through a VDM conditioned on RGB and event data.

\paragraph{Event-based video frame interpolation.}
Events are rich in high-frequency spatio-temporal information, which is valuable for video frame interpolation. Early event-guided video interpolation methods employed warping, synthesis, and motion estimation~\cite{tulyakov2021timelens,tulyakov2022timelenspp,kim2023cbmnet}, with extensions to blurry inputs~\cite{zhang2022evdi,sun2023refid}. More recently, VDM-EVFI~\cite{chen2025repurposing} and Lin~\etal~\cite{lin2026eventdit} incorporate event information into pretrained video diffusion models for frame interpolation. Unlike these methods, which interpolate LDR frames at the same exposure, we use events to jointly reconstruct both motion and HDR content across different exposures.

\paragraph{Generative priors for HDR.}
Learned single-image HDR reconstruction hallucinates the content lost to saturation~\cite{eilertsen2017hdrcnn}. More recently, video diffusion models have been used for generating an exposure bracket from a single LDR image~\cite{talegaonkar2026singleshot}. For video, SDR2HDR~\cite{tedla2026sdr2hdr} predicts exposure-bracketed videos from an SDR video with a generative video model and merges them, DiffHDR~\cite{yu2026diffhdr} treats LDR-to-HDR conversion as radiance inpainting in the latent space of a video diffusion model using a Log-Gamma encoding, and Korem~\etal~\cite{logencoding2026} align HDR video with a pretrained video latent space through a logarithmic encoding. All of these methods demonstrate that video diffusion models contain rich priors about dynamic range. These methods convert a single LDR stream, so clipped regions must be inferred from the prior. Moreover, video diffusion models generate short clips. Our method builds on these ideas of strong HDR priors with proper logarithmic encoding and grounds the generation in real exposure brackets and events, and extends it to long videos with MultiDiffusion-style inference over overlapping windows~\cite{bartal2023multidiffusion}.

\section{Preliminaries}
\paragraph{Event Cameras.}
Event cameras independently monitor changes in logarithmic light intensity at each pixel with microsecond temporal resolution. An \textit{event} occurs for pixel $\px$ at time $\tev_e$ when its time-varying log intensity $\logI(\px,\tev)$ deviates outside $\pm C$ from a reference value $\lref(\px)$. The pixel then reports the timestamp $\tev_e$ and the event polarity $\pol = \mbox{sgn}\left[\logI(\px,\tev_e) - \lref(\px)\right]$. The reference intensity for the pixel resets to $\logI(\px,\tev_e)$.
\begin{equation}
  \begin{cases}
    \logI(\px, \tev) - \lref(\px) \geq C & \text{ON},\ \pol = +1, \\
    \logI(\px, \tev) - \lref(\px) \leq -C & \text{OFF},\ \pol = -1.
  \end{cases}
  \label{eq:event-model}
\end{equation}
The resulting asynchronous spatio-temporal event stream $\estream = \{(\px_n, \tev_n, \pol_n)\}_n$ records changes in scene brightness rather than absolute intensity.
The logarithmic response and independent pixel operation allow event cameras to capture high-speed intensity variations with minimal motion blur and a dynamic range exceeding $120\,\mathrm{dB}$~\cite{lichtsteiner2008dvs,gallego2020event}.
\paragraph{Latent video diffusion.}
\label{sec:prelim-vdm}
Latent video diffusion models~\cite{rombach2022ldm,blattmann2023svd,wan2025} consist of an encoder $\vaeenc:\bf{x}\rightarrow \bf{z}$ and a
decoder $\vaedec:\bf{z}\rightarrow\bf{x}$, which map an RGB video $\mathbf{x}$ to and from a lower-dimensional latent vector $\bf{z}$.
The diffusion model is trained to operate in this latent space. Given a condition $\mathbf{c}$, such as a text prompt or an
image, inference starts from Gaussian noise and transforms it over $\nsteps$ steps into a clean latent $\lat_0$, which is
decoded into a video, $\vaedec(\lat_0)$. In this work we use Wan2.2-TI2V-5B~\cite{wan2025}, which is a diffusion transformer (DiT)~\cite{peebles2023dit}  based video diffusion model.

Wan is trained using flow matching~\cite{lipman2023flowmatching}. Given a clean latent $\lat_0 = \vaeenc(\mathbf{x})$ and Gaussian noise $\noise \sim \mathcal{N}(\mathbf{0}, \mathbf{I})$, the noisy latent at noise level $\sig \in [0,1]$ is defined as
\begin{equation}
  \lat_\sig = (1-\sig)\lat_0 + \sig\noise.
  \label{eq:fm-path}
\end{equation}
A diffusion transformer~\cite{peebles2023dit} $\net$ is trained to predict the velocity $\noise - \lat_0$ along this path by minimizing
\begin{equation}
  \loss = \mathbb{E}_{\lat_0,\,\noise,\,\sig}
  \big\|\net(\lat_\sig,\sig,\mathbf{c}) - (\noise-\lat_0)\big\|_2^2,
  \label{eq:fm-loss}
\end{equation}
where $\mathbf{c}$ denotes the conditioning inputs. At inference, samples are generated by integrating the learned velocity field from pure noise ($\sig=1$) to clean data ($\sig=0$). The per-token timestep formulation allows conditioning image latents to be concatenated with noisy video latents along the token sequence, assigning timestep $0$ to conditioning tokens while denoising the remaining tokens. We build on this mechanism to condition on RGB and event data in \cref{section:method}.
\paragraph{HDR Imaging.}
High dynamic range (HDR) imaging aims to capture a wide range of scene radiances, from dark shadows to bright highlights. Conventional cameras have limited dynamic range due to sensor saturation and noise, requiring specialized sensors or multiple exposures to recover HDR content. We denote an HDR video as $\{\hdr{\fidx}\}_{\fidx=1}^{T}$, where $\hdr{\fidx} \in \mathbb{R}_+^{3 \times H \times W}$ represents the linear radiance at frame $\fidx$. Given a peak-normalized HDR frame $\hdrn{\fidx} = \hdr{\fidx}/\peak$, an LDR observation can be simulated as
\begin{equation}
    \ldr{\fidx} = \mathrm{clip}\left(\aegain\, 2^{\evoff}\, \hdrn{\fidx}, 0, 1\right)^{1/\dgamma},
    \label{eq:ldr-formation}
\end{equation}
where $\aegain$ denotes the auto-exposure gain, $\evoff$ the exposure offset in EV ($+1$\,EV doubles the exposure), and $\dgamma=2.2$ approximates the sRGB transfer function. Recently, diffusion models have demonstrated strong priors for HDR reconstruction, including generating exposure brackets from a single LDR image using video diffusion models~\cite{talegaonkar2026singleshot}. These advances motivate leveraging generative priors for HDR video reconstruction while grounding the predictions in physical measurements.

\section{Method}
\label{section:method}
EvECam is a single, unified video model that generates HDR videos conditioned on multimodal inputs comprising RGB frames with alternating exposures and event camera data. We start with Wan-2.2 as the base video model, and incorporate mechanisms to support fine-tuning on multimodal (RGB, event) conditioning. Our multimodal conditioning strategy (\cref{sec:multimodal_conditioning}) allows the model to leverage not just the token position, but also its modality (RGB/event) semantics and finer-grained attributes like exposure. We train the model on simulated multimodal event-HDR pairs, while demonstrating strong generalization on self-captured real data. We support long-horizon inference enabled by training on diverse relative orderings of RGB and event tokens~\cref{sec:long-horizon}.

\subsection{Multimodal conditioning}
\label{sec:multimodal_conditioning}
\begin{figure*}[ht]
    \centering
    \includegraphics[width=0.9\linewidth]
    {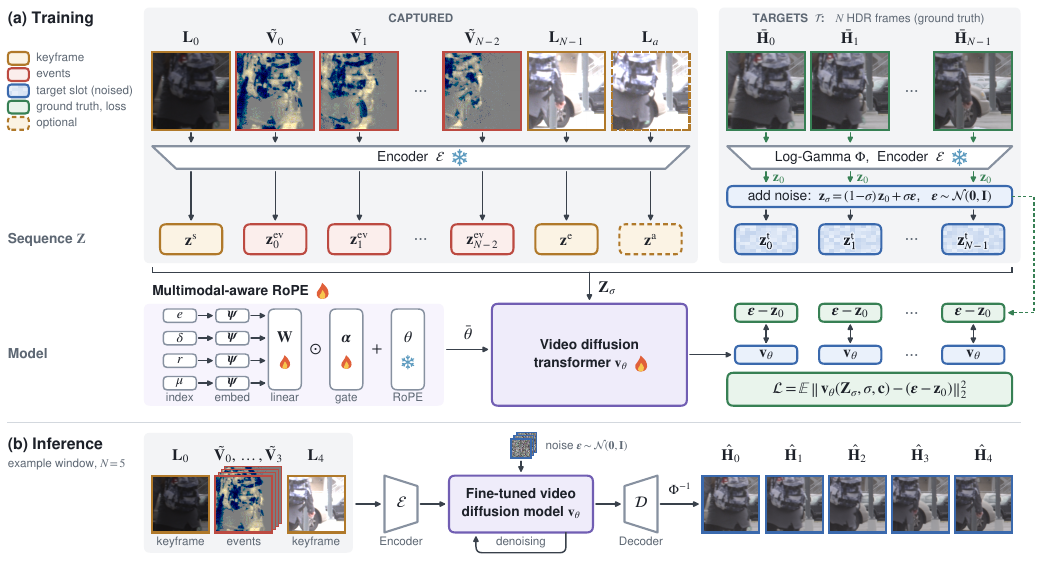}
    \caption{\textbf{Method overview.}
\emph{(a)~Training.} LDR keyframes ($\ldr{}$), events ($\evrgb{}$), and log-gamma encoded HDR targets ($\hdrn{}$) are encoded by $\mathcal{E}$ and patchified into tokens. An optional anchor, $\ldr{a}$, can also be included in between the brackets. Our multimodal-aware RoPE modifies token rotation angles using learned gated offsets based on exposure ($\eidx$), encoding ($\encbit$), time ($\tidx$), and modality ($\modbit$). The resulting tokens condition $\net$ during fine-tuning.
\emph{(b)~Inference.} Conditioned on input latents, the model denoises Gaussian noise into output latents, which are decoded and inverse log-gamma transformed ($\Phi^{-1}$) into HDR frames.}
    \label{fig:method_overview}
\end{figure*}

We outline here the tokenization strategy specific to each of the modalities, RGB and events, shown in \cref{fig:method_overview}a.

\paragraph{RGB tokens.}
The model takes in low dynamic range RGB images at different exposures and intermediate event data. The RGB images are encoded with the Wan-2.2 VAE, and are patchified to form RGB tokens. At training time, we simulate LDR frames from the HDR video using \cref{eq:ldr-formation}, with per-frame auto-exposure gains and varying EV offsets. These LDR frames are then encoded with the frozen VAE and patchified to RGB tokens ($\lats, \late$) for conditioning the model on the start and end RGB frames.

\paragraph{Event tokens.}
We transform the events into a pseudo-RGB image $\evrgb{\kidx} \in [-1,1]^{3 \times H \times W}$ following the multi-stack representation in~\cite{chen2025repurposing}, whose three channels  accumulate progressively more recent fractions of the events. This representation is used to encode scene dynamics across different timescales. The frozen VAE then encodes this representation as $\latev{\kidx}$ as shown in \cref{fig:method_overview}.

\paragraph{Multimodal-aware RoPE.}
\label{multimodal_aware_rope}

Rotary position encoding~\cite{su2024roformer} (RoPE) encodes token positions by rotating queries and keys by position-dependent angles $\theta$. We extend RoPE to encode multimodal information by associating each token with an index vector $\idxvec{}$ containing modality and exposure specific attributes per token.

 The index vector $\mathbf{u}= (e, \delta, r, \modbit)$ contains four attributes. The \emph{exposure index} $\eidx = \log_2(\aegain\,2^{\evoff})$ specifies the exposure offset between an LDR keyframe and the target radiance scale. The \emph{encoding bit} $\encbit$ distinguishes gamma-encoded keyframes from log-gamma-encoded targets. The \emph{time index} $r$ specifies temporal position, while the \emph{modality bit} $\modbit$ distinguishes RGB and event tokens. See ~\cref{tab:indices} for an illustration of the index values corresponding to the different types of tokens used in training.

We then predict an angular offset per token as
\begin{equation}
    \drang = \gate \odot \rproj(\sinemb{\idxvec{}}),
    \label{eq:rope}
\end{equation}
where $\sinemb{\cdot}$ denotes sinusoidal embedding, $\rproj$ is a learned projection, and $\gate$ is a learned gate initialized to zero. Both the projection and gate are shared across the DiT blocks. Zero initialization preserves the pretrained model at the start of fine-tuning, similar to ControlNet~\cite{zhang2023controlnet}. Adding this offset to the original RoPE angles incorporates multimodal information into the attention mechanism. Similar to Tedla~\etal~\cite{tedla2026sdr2hdr}, we incorporate exposure $(e)$, encoding $(\delta)$, and position-specific $(r)$ attributes per-token, and additionally a modality attribute $(\mu)$ to distinguish RGB and event tokens.

\begin{table}
  \centering
  \footnotesize
  \setlength{\tabcolsep}{6pt}
  \begin{tabular}{@{}llcccc@{}}
    \toprule
    \multicolumn{2}{@{}l}{Slot} & $\eidx$ & $\encbit$ & $\tidx$ & $\modbit$ \\
    \midrule
    Start keyframe            & $\lats$          & $\eidxi{0}$     & 1 & $0$                  & 0 \\
    Event interval $\kidx$   & $\latev{\kidx}$  & 0               & 0 & $\kidx + \tfrac12$   & 1 \\
    End keyframe              & $\late$          & $\eidxi{\nf-1}$ & 1 & $\nf - 1$            & 0 \\
    Anchor                   & $\lata$          & $\eidxi{\apos}$ & 1 & $\apos$              & 0 \\
    Target frame $\fidx$     & $\latt{\fidx}$   & 0               & 0 & $\fidx$              & 0 \\
    \bottomrule
  \end{tabular}
  \caption{\textbf{Conditioning indices $\idxvec{} = (\eidx, \encbit, \tidx, \modbit)$}  incorporate exposures, modalities, and semantics per-token during training.}
  \label{tab:indices}
\end{table}

\subsection{Training and inference}
\label{sec:finetuning_algorithm}
For training, we sample windows of length $\nf \in \{3, \dots, 10\}$ number of frames from the dataset and randomize the conditioning to support arbitrary RGB and event frame configurations, unlike event-based interpolation methods~\cite{chen2025repurposing, lin2026eventdit} that assume fixed RGB endpoints. As shown in \cref{fig:method_overview}a, we randomize exposures to generate LDR conditioning frames, randomly mask either endpoint, and optionally include an interior LDR anchor. We fine-tune only the Wan DiT with rank-$64$ LoRA adapters~\cite{hu2022lora} on attention and feed-forward projections, using the flow-matching objective (\cref{eq:fm-loss}).
\paragraph{Fine-tuning on HDR targets.}
\label{sec:log_gamma_map}
The Wan VAE is trained on LDR videos, creating a distribution mismatch that prevents faithful reconstruction of linear HDR intensities. Following DiffHDR~\cite{yu2026diffhdr}, we therefore encode HDR targets using a Log-Gamma transformation:
\begin{equation}
  \tgt{\fidx} = 2\, \lgcode{\hdrn{\fidx}} - 1, \qquad
  \lgcode{x} = \left( \frac{\log(1 + \lgamma x)}{\log(1 + \lgamma)} \right)^{1/\lgamma},
  \label{eq:loggamma}
\end{equation}
with $\lgamma = 5$, which compresses the HDR range to match the VAE's training distribution. The decoded output is mapped back to $\hat{\mathbf{H}}_{\fidx} = \lginv{(\hat{\mathbf{X}}_{\fidx} + 1)/2}$, on the same peak-normalized scale as the targets $\hdrn{\fidx}$.%
\paragraph{Inference.}
At inference, EvECam supports flexible conditioning. In the standard interpolation setting, the inputs are LDR RGB frames at the start and end of the window and the events in between, tokenized as in \cref{sec:multimodal_conditioning} (\cref{fig:method_overview}b). Starting from Gaussian noise, the target latents are denoised over $\nsteps$ sampling steps, decoded with $\vaedec$, and mapped back to linear radiance by inverting the Log-Gamma code (\cref{eq:loggamma}). Because training randomizes the composition of the conditioning tokens, our model handles a broader class of inputs, \eg a single RGB frame at either the start or the end of the window.
\vspace{-1em}
\paragraph{Long-horizon reconstruction.}
\label{sec:long-horizon}
This flexibility also lets us decode a continuous RGB-event stream into an HDR video. We split the stream into overlapping sliding windows and denoise them jointly, following MultiDiffusion~\cite{bartal2023multidiffusion}. After each denoising step, we average the latents in the overlapping frames across windows, and each frame's latent is replaced by the weighted average of its estimates from every window that contains it. This substantially reduces errors at window boundaries as shown in ~\cref{fig:long_range_recon}.

\section{Experiments}
\begin{table*}[t]
  \centering
  \footnotesize
  \setlength{\tabcolsep}{3.5pt}
  \begin{tabular}{@{}lcccccccc@{}}
    \toprule
    & & & \multicolumn{6}{c}{HdM-9 / DML-10} \\
    \cmidrule(l){4-9}
    Method & Frames & Ev. & PSNR-$\mu$ & SSIM-$\mu$ & TC & CVVDP & Q$^*$-PSNR & Q$^*$-SSIM \\
    \midrule
    \multicolumn{9}{@{}l}{\emph{Sparse capture: 2 of 5 frames}} \\
    \textbf{\textbf{EvECam} (Ours)} & 2 Alt SDR & \checkmark & \textbf{30.7}/\textbf{34.3} & \textbf{.81}/\textbf{.94} & \textbf{31.7}/\textbf{36.7} & \textbf{7.72}/\textbf{8.72} & \textbf{25.2}/\textbf{30.1} & \textbf{.66}/\textbf{.89} \\
    \textbf{EvECam} w/o events & 2 Alt SDR & -- & 27.9/30.8 & .77/.92 & 29.0/33.6 & 6.45/7.80 & 22.9/27.6 & .61/.85 \\
    TimeLens$\to$SDR2HDR$^\dagger$ & 2 SDR & \checkmark & 26.2/29.2 & .75/.90 & 29.3/33.3 & 4.84/6.44 & 21.1/24.0 & .60/.84 \\
    TimeLens$\to$DiffHDR$^\dagger$ & 2 SDR & \checkmark & 23.2/28.9 & .69/.90 & 28.3/33.0 & 3.12/5.58 & 18.3/23.7 & .51/.83 \\
    VDM-EVFI$\to$SDR2HDR$^\dagger$ & 2 SDR & \checkmark & 26.2/29.3 & .77/.90 & 30.0/34.5 & 4.90/6.22 & 21.2/23.9 & .62/.84 \\
    VDM-EVFI$\to$DiffHDR$^\dagger$ & 2 SDR & \checkmark & 23.7/29.8 & .72/.91 & 29.3/34.0 & 3.38/5.77 & 18.9/24.4 & .53/.84 \\
    \midrule
    \multicolumn{9}{@{}l}{\emph{Dense capture: every frame}} \\
    SDR2HDR$^\dagger$~\cite{tedla2026sdr2hdr} & 5 SDR & -- & 26.8/30.0 & .78/.92 & 30.4/35.4 & 5.25/6.77 & 21.8/25.0 & .62/.86 \\
    DiffHDR$^\dagger$~\cite{yu2026diffhdr} & 5 SDR & -- & 23.7/30.4 & .71/.92 & 29.1/34.5 & 3.51/5.85 & 19.0/25.2 & .52/.84 \\
    HDRFlow~\cite{xu2024hdrflow} & 5 Alt SDR & -- & \textbf{41.6}/\textbf{45.9} & \textbf{.95}/\textbf{.99} & \textbf{36.6}/\textbf{42.2} & \textbf{9.25}/\textbf{9.56} & \textbf{34.6}/\textbf{40.6} & \textbf{.87}/\textbf{.98} \\
    \bottomrule
  \end{tabular}
  \caption{\textbf{Quantitative comparison} on the test datasets. All methods are scored on the same windows and interior frames, with 8-bit inputs. \emph{Frames}: captures per window (Alt SDR: Alternating LDR frames of known exposure, SDR: auto-exposed frames). $^\dagger$Unknown output scale, aligned by the best single gain. PSNR, TC and Q$^*$-PSNR in dB, CVVDP in JOD. Best per capture regime in bold.}
  \label{tab:matched}
\end{table*}
\begin{figure*}[ht]
    \centering
    \includegraphics[width=1.0\linewidth]{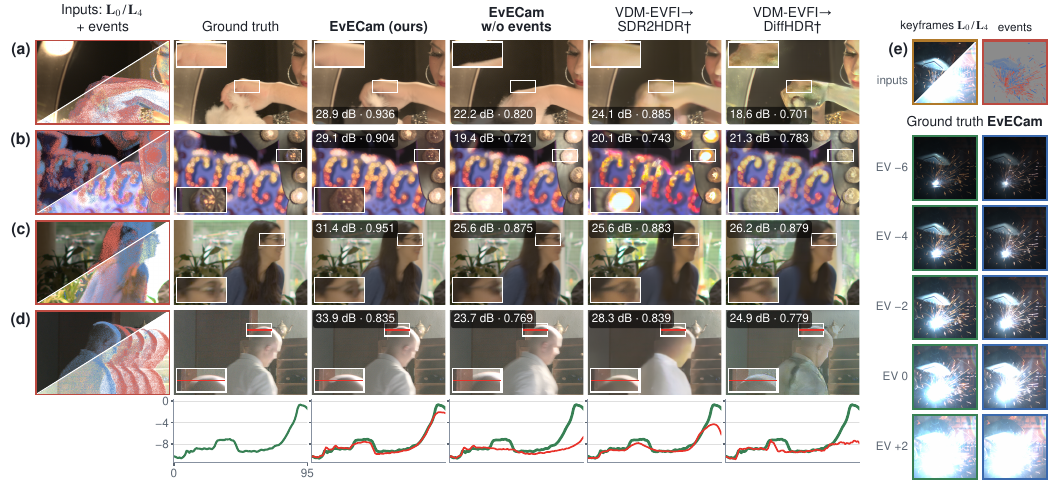}
    \caption{\textbf{Qualitative comparison for sparse capture methods.} Column 1 shows the inputs to our model: low (L0) and high (L4) exposure RGB keyframes overlayed with the events (red-blue). (a)-(d) EvECam with events outperforms all baselines both qualitatively (see insets) while achieving the highest fidelity with the ground truth as measured in global metrics PSNR-$\mu$, SSIM-$\mu$ overlayed on the reconstructions, as well as a local cross section for (d) visualized in the last row. (e) We also maintain high fidelity over different exposures with the ground truth HDR image, as shown in the exposure sweep from EV-6 to EV+2.}
    \label{fig:qualitative_results}
\end{figure*}
\subsection{Training and evaluation data}
\label{sec:data}
We train on the cinematic HDR video dataset HdM-HDR-2014~\cite{froehlich2014hdm}. Due to the lack of large-scale paired event-HDR video datasets, we simulate events using the linear HDR frames with the standard event generation model~\cite{gallego2020event} (\cref{eq:event-model}), with randomized contrast thresholds. Following Tedla~\etal~\cite{tedla2026sdr2hdr}, we hold out the same $9$ scenes for testing and one additional scene for validation.
\paragraph{Test windows.}
\label{sec:quant}
We test on the $9$ held-out HdM-HDR-2014 scenes (\emph{HdM-9}) and $10$ scenes from the UBC DML-HDR dataset~\cite{dmlhdr} (\emph{DML-10}). From each scene we take nine $512 \times 320$ crops at fixed, evenly spaced, non-overlapping positions ($3 \times 3$ grid), each at an independent start time drawn at random with a fixed seed, giving $81$ and $90$ windows of $\nf = 5$ frames respectively. Given LDR keyframes at EV~$-3$ and EV~$+2$ at frames $0$ and $4$ and the events between them, each method reconstructs the three interior frames, on which it is scored in ~\cref{tab:matched}. We demonstrate other configurations of inputs in the supplement. %
\paragraph{Real captures.}
We also test on two sequences from our custom-built hybrid system (\cref{fig:real}) that pairs an 8-bit linear RGB camera cycling three exposures with an event camera behind a beam splitter: \emph{Gesture} (outdoor) and \emph{Lab} (indoor). Because there is no HDR ground truth, we evaluate our output against RGB captures not given to the model (\cref{sec:real}).
\paragraph{Baselines.}
As of the writing of this paper, we are not aware of any generative method that jointly uses sparse LDR exposure brackets and event streams to reconstruct HDR video. The closest approaches fuse alternating-exposure frames with events~\cite{samra2022hybrid} and spiking cameras~\cite{chang2023spikergb} using supervised learning approaches, or in concurrent work, use a single LDR and events~\cite{wang2026hivediff}. However, their implementations are unavailable (see the supplement for other related work). We therefore evaluate our method against two kinds of baselines (\cref{tab:matched}):
\begin{itemize}
    \item \emph{Same capture budget:} Given two LDR frames and the events between them, we construct two-stage pipelines using existing approaches. We first interpolate missing frames using TimeLens~\cite{tulyakov2021timelens} or VDM-EVFI~\cite{chen2025repurposing} with \textit{non-alternating} SDR exposures and events, then convert the resulting SDR video to HDR using SDR2HDR~\cite{tedla2026sdr2hdr} or DiffHDR~\cite{yu2026diffhdr}. We also evaluate our model trained without event conditioning.
    \item \emph{Dense capture:} We evaluate SDR2HDR and DiffHDR using all five LDR frames, and HDRFlow~\cite{xu2024hdrflow} using alternating-exposure frames. These methods require $2.5\times$ more RGB captures and serve as reference baselines rather than direct competitors.
\end{itemize}
\paragraph{Metrics.}
We report \psnrmu\ and \ssimmu\ after $\mu$-law tone mapping ($\mulaw = 5000$) of peak-normalized radiance, following standard HDR evaluation protocols~\cite{kalantari2019alternating,xu2024hdrflow}. For video-based evaluation, we measure temporal consistency (\tc) using \psnrmu\ between predicted and ground-truth frame-to-frame differences. ColorVideoVDP (CVVDP)~\cite{mantiuk2024cvvdp} evaluates perceptual quality in just-objectionable-difference (JOD) units (we use display configuration from Tedla~\etal~\cite{tedla2026sdr2hdr}). Q$^*$-PSNR and Q$^*$-SSIM~\cite{cao2024hdrqa} compare prediction and reference through a stack of LDR exposures fitted to the prediction, so they are unaffected by its global scale. We also include perceptually uniform metrics, PU-PSNR and PU-SSIM ~\cite{mantiuk2021pu21} in the supplement. All LDR and SDR inputs, including our keyframes, are 8-bit. Methods that are given the exposure of their inputs (ours, HDRFlow) are scored directly on their outputs, while SDR2HDR, DiffHDR and the cascades built on them output radiance at an unknown scale and are aligned, per window, by the single gain that maximizes \psnrmu\ against the ground truth (marked $\dagger$).
\begin{figure}
    \centering
    \includegraphics[width=1\linewidth]{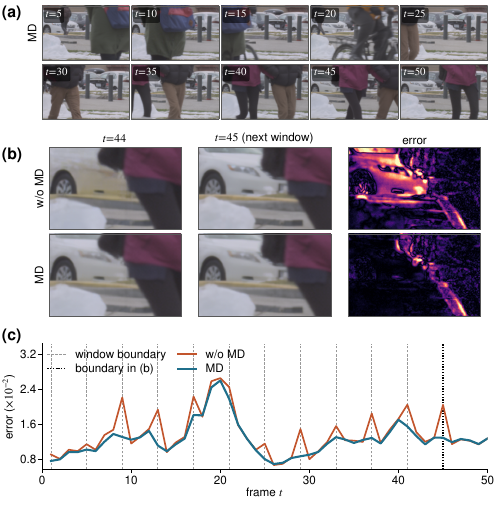}
    \caption{\textbf{Long-horizon reconstruction} of a 51-frame scene from 13 keyframes and the events between them, with nine-frame windows that overlap over five frames. (a)~Our output with MultiDiffusion (MD)~\cite{bartal2023multidiffusion}. (b)~Window boundary $44{\to}45$. Denoised independently (w/o MD), the two windows disagree: the car changes color and the error is large. MD removes the jump. (c)~Per-frame mean of this error shows independent windows spike at the window boundaries (dashed).}
    \label{fig:long_range_recon}
\end{figure}
\begin{figure}
    \centering
    \includegraphics[width=1\linewidth]{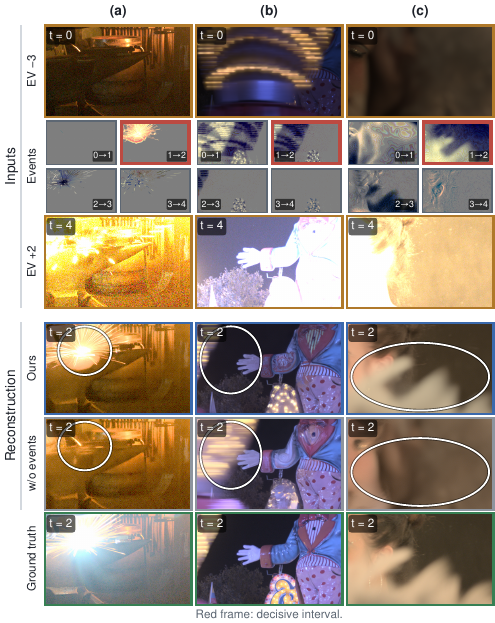}
    \caption{
\textbf{Events carry information that keyframes miss.}
Three scenarios (a-c) illustrate how leveraging events between RGB keyframes (inputs) enables more plausible recovery of details captured \emph{only} by events (red boxes) but missing from the keyframes, compared to reconstruction without event conditioning.
}
    \label{fig:extreme_case}
\end{figure}
\begin{table}[t]
  \centering
  \footnotesize
  \setlength{\tabcolsep}{5pt}
  \begin{tabular}{@{}lcccc@{}}
    \toprule
    & & \multicolumn{2}{c}{PSNR of held-out capture (dB) $\uparrow$} & \\
    \cmidrule(lr){3-4}
    Sequence & Windows & HIGH & MED & Bias (stops) \\
    \midrule
    Gesture & 4 & 23.15 & 21.72 & $-$0.10 \\
    Lab & 4 & 24.29 & 26.00 & $-$0.28 \\
    \bottomrule
  \end{tabular}
  \caption{\textbf{Real captured data.} Mean PSNR between each held-out capture and our output re-exposed to that capture's
  measured exposure (8-bit code values, well-exposed pixels). Bias: median brightness error in stops.
  Other settings are in the supplement.}
  \label{tab:real}
\end{table}
\subsection{Results}
\paragraph{Comparison.}
EvECam outperforms every sparse capture method on both test sets and on all six metrics (\cref{tab:matched}),  it improves \psnrmu\ over the strongest cascade by a few dB on HdM-9 and DML-10. Training the same model without events also results in a loss of a few dB. To highlight this loss, \cref{fig:extreme_case} shows reconstructions on extreme cases where events are triggered in between keyframes and contain information that neither keyframe contains. Our model also exceeds the dense generative methods, which see a frame at every time step, by several dB. Only HDRFlow, which takes in alternating exposures at every frame ($2.5\times$ our capture budget), scores higher. Q$^*$, which fits the exposure of every prediction, also ranks our model above every method except HDRFlow. \cref{fig:qualitative_results} shows qualitative improvements of our method compared to other sparse capture methods, as well as an example exposure sweep for a scene with very high dynamic range in \cref{fig:qualitative_results}(e).
\paragraph{Long-horizon reconstruction.}
Unlike interpolation methods~\cite{chen2025repurposing} trained on a fixed RGB-event-RGB ordering, we support diverse temporal orderings of RGB and event tokens. This flexibility enables MultiDiffusion-style joint denoising of overlapping windows, whose input configurations vary across windows (\cref{sec:long-horizon}, \cref{fig:teaser_figure}). As shown in \cref{fig:long_range_recon}, joint denoising eliminates the visible discontinuities caused by independently denoising and stitching windows.
\subsection{Results on real captured data}
\label{sec:real}
\begin{figure}[t]
  \centering
  \includegraphics[width=\linewidth]{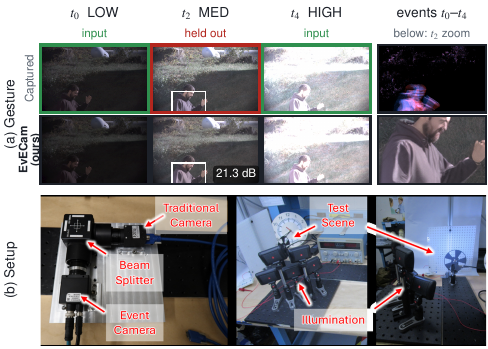}
  \caption{\textbf{Reconstructions on self-captured real data.} (a) One test outdoor scene \emph{(Gesture)} from our hybrid RGB--event rig. Column 2 shows a held out capture at $t_2$ (red), and our output visualized after re-exposing it to the same exposure (PSNR shown). Right: Visualized events and a magnified output at $t_2$. (b)~Our capture setup: a beam splitter is used to align an RGB camera and an event camera (left). A test scene and its illumination (right).}
  \label{fig:real}
\end{figure}

We demonstrate generalization of EvECam without additional fine-tuning to real data captured from our custom-hardware setup in \cref{fig:real}. The RGB camera alternates between three exposures (LOW, MED, HIGH) at 12 FPS. In each window, the model receives a LOW and a HIGH capture and the events between them, and we evaluate on the three alternating-exposure captures in between, which are held out (\cref{fig:real} (held out), details in the supplement). \cref{tab:real} shows PSNR for frames re-exposed to the held-out HIGH and MED captures.
\subsection{Ablation studies}
We retrain our model without events and without the multimodal-aware RoPE (\cref{multimodal_aware_rope}) in (\cref{tab:ablations}). Without events, the model loses the motion between the keyframes. \psnrmu, \tc, and Q$^*$-PSNR all drop. Without the RoPE offset, the motion largely survives (as shown by the similar \tc\ and Q$^*$-PSNR) but the absolute radiance scale as indicated by \psnrmu\ drops by $7.3$ and $8.3$\,dB, because the model no longer knows the exposure of each keyframe.
\begin{table}[t]
  \centering
  \footnotesize
  \setlength{\tabcolsep}{3pt}
  \resizebox{\linewidth}{!}{%
  \begin{tabular}{@{}lcccc@{}}
    \toprule
    & \multicolumn{4}{c}{HdM-9 / DML-10} \\
    \cmidrule(l){2-5}
    Model & PSNR-$\mu$ & SSIM-$\mu$ & TC & Q$^*$-PSNR \\
    \midrule
    Ours & \textbf{30.7}/\textbf{34.3} & \textbf{.81}/\textbf{.94} & \textbf{31.7}/\textbf{36.7} & \textbf{25.2}/\textbf{30.1} \\
    w/o events & 27.9/30.8 & .77/.92 & 29.0/33.6 & 22.9/27.6 \\
    w/o multimodal RoPE & 23.4/26.0 & .76/.93 & 31.1/36.3 & 24.5/29.5 \\
    \bottomrule
  \end{tabular}}
  \caption{\textbf{Ablations.} All models are trained for 9,000 steps from the same initialization and scored as in \cref{tab:matched} (best in bold).}
  \label{tab:ablations}
\end{table}

\section{Discussion}
\label{sec:discussion}
We presented EvECam, a generative framework for reconstructing high-frame-rate HDR video from sparse, alternating-exposure LDR keyframes and intervening event streams. EvECam introduces a multimodal-aware RoPE mechanism for jointly conditioning on RGB and event tokens, enabling flexible interpolation and extrapolation at inference time. This flexibility supports long-horizon HDR video reconstruction through joint denoising of overlapping windows, reducing temporal boundary artifacts (\cref{fig:long_range_recon}). We demonstrate a unified solution to interpolation and exposure fusion, which surpasses chaining previous SOTA models.
\paragraph{Limitations and future work.}
Our model is trained on a single HDR video dataset, with events from an idealized simulator that, apart from randomized contrast thresholds, ignores sensor noise, bandwidth limits, and other non-idealities of real event
pixels. Collecting a large paired event--HDR video dataset, and training with more realistic event models~\cite{hu2021v2e,lin2022dvsvoltmeter} would help close the sim-to-real gap. Our event representation, borrowed from event-based interpolation~\cite{chen2025repurposing} and encoded by a VAE trained on RGB video, also discards information that a learned event encoder could preserve. Similar to other diffusion-based methods, our model is slower than real-time feed-forward HDR methods~\cite{xu2024hdrflow}, motivating few-step distillation~\cite{li2026evdiff}. More broadly, our results motivate grounding generative video models in complementary sensors to recover information beyond individual measurements.

\section*{LLM Usage Statement}
We used Claude (Anthropic) as an AI-assisted tool for manuscript editing, including improving clarity, organization, and conciseness, as well as checking consistency across the paper and supplementary material. We also used Claude to assist with code development and visualization scripts. All scientific ideas, experimental results, and conclusions were developed or independently verified by the authors, who reviewed and revised the AI-assisted outputs and take full responsibility for the final work.

\clearpage
\maketitlesupplementary
\setcounter{page}{1}
\setcounter{section}{0}\renewcommand{\thesection}{\Alph{section}}
\setcounter{figure}{0}\renewcommand{\thefigure}{S\arabic{figure}}
\setcounter{table}{0}\renewcommand{\thetable}{S\arabic{table}}
\setcounter{equation}{0}\renewcommand{\theequation}{S\arabic{equation}}

In this supplement, we outline the implementation details (\cref{sec:impl}), the evaluation protocol and baselines (\cref{sec:supp-eval}), additional results (\cref{sec:supp-results}), details of the real captures (\cref{sec:supp-real}), a comparison with related methods (\cref{sec:supp-related}), and a description of the accompanying videos (\cref{sec:supp-videos}).

\section{Implementation details}
\label{sec:impl}

\paragraph{Model.}
We fine-tune Wan2.2-TI2V-5B~\cite{wan2025} with LoRA adapters (rank $64$, $\alpha = 64$) on the query, key, value and output projections of all attention layers and on the feed-forward layers of its $30$ transformer blocks. The VAE, the text encoder and all base weights stay frozen, and the text prompt is empty. The only other trainable parameters are the RoPE offset of \cref{eq:rope}: a linear map $\rproj$ from the concatenated $64$-dimensional sinusoidal embeddings of the four indices to one angle offset per rotary frequency pair, and a per-pair gate $\gate$ initialized to zero. This offset is gated and added to the rotary angles; a single offset module is shared by the self-attention layers of all blocks and is constant over the spatial tokens of a slot. In total, $161$M parameters are trained.

\paragraph{Two-stage training.}
We first train the LoRA weights for event-based LDR interpolation on the real events of BS-ERGB~\cite{tulyakov2022timelenspp}. The HDR model is initialized from these LoRA weights, with a new optimizer and the gate $\gate$ at zero, and trained on HdM-HDR-2014~\cite{froehlich2014hdm} with simulated events for $9{,}000$ steps.

\paragraph{Optimization.}
We use AdamW (learning rate $10^{-4}$ with $200$ warm-up steps, weight decay $0.01$, gradient clipping at $1$), bf16 mixed precision and gradient checkpointing on four $40$\,GB A100 GPUs. In training, each GPU processes one window with eight accumulation steps (effective batch size $32$); $9{,}000$ steps take around $21$\,h with a peak memory of $16$\,GB per GPU. We train with the flow-matching loss and the shifted noise schedule of Wan2.2.

\paragraph{Training windows.}
For training, we use the $23$ HdM-HDR-2014 scenes outside the test and validation sets (\cref{sec:supp-eval}). A window has $\nf \sim \mathcal{U}\{3, \dots, 10\}$ consecutive frames ($25$\,fps) with one random $512 \times 320$ crop for all frames and is normalized by its peak luminance (\cref{eq:ldr-formation}). Each keyframe gets an EV offset $\evoff \in \{-3, +2\}$ at random and the auto-exposure gain $\aegain$ that maps the median luminance of its frame to $0.18$. Both keyframes are given with probability $0.5$, only the start or only the end keyframe with probability $0.25$ each; a missing keyframe becomes a zero latent with $\eidx = \encbit = 0$. To support additional keyframes in between, an additional LDR keyframe (anchor) is placed at a random interior frame with probability $0.5$.
\paragraph{Inference.}
We take $30$ Euler steps from a fixed seed, without classifier-free guidance. A five-frame window takes about $15$\,s on one A40 GPU.
\paragraph{Long horizon reconstruction.}
For the long-horizon reconstruction in \cref{fig:long_range_recon}, we run inference on $15$ windows of length $\nf = 9$ simultaneously. Every frame of the clip has a single latent, initialized from one shared noise sample, and all windows are denoised together: at every denoising step, each window updates the latents of its own frames, and each frame's latent is then replaced by the weighted average of the updates from all windows that contain it. A window's weight falls off linearly from $1$ at its center to $0.05$ at its first and last frames, so each frame is determined mostly by the windows in which it lies near the center.

\paragraph{Code.}
We will release our code, the trained model weights and miscelleneous scripts.

\paragraph{Events.}
We simulate events on the log luminance $\log(Y + 10^{-3})$ of the linear HDR frames, assuming it changes linearly between frames without noise or a refractory period. The contrast threshold $\Cthr$ is drawn log-uniformly from $[0.1, 0.5]$ per training window, independently for ON and OFF events, and is $0.2$ at test time.

\section{Evaluation details}
\label{sec:supp-eval}

\paragraph{Metrics.}
All metrics in the paper use the three interior frames and are averaged over windows. CVVDP~\cite{mantiuk2024cvvdp} simulates viewing on the HDR display of Tedla~\etal~\cite{tedla2026sdr2hdr} ($1000$\,cd/m$^2$ peak, $10^6{:}1$ contrast, $10$\,lux ambient light), with the window peak mapped to the display peak. Q$^*$ uses the official code of Cao~\etal~\cite{cao2024hdrqa}, with $5{,}000$ Adam steps per exposure fit. PU-PSNR and PU-SSIM (\cref{tab:supp-pu}) use radiance clipped to $[0, 1]$ and scaled to $4000$\,cd/m$^2$~\cite{mantiuk2021pu21}.

\paragraph{Baselines.}
\label{sec:supp-baselines}
All baselines use their official weights and default settings, at $512 \times 320$. The SDR inputs of the cascades and of the dense SDR2HDR and DiffHDR are rendered from the ground truth with one auto-exposure per window (median luminance of the first frame mapped to $0.18$).

We do not compare against HIVE-Diff~\cite{wang2026hivediff}, which appeared shortly before our submission. Its code is public but its weights are not. Additionally, it extends a single LDR reference frame forward in time with events, whereas our main setting provides two keyframes at different exposures and evaluates the frames between them; the two methods overlap only in our single-keyframe configuration (\cref{fig:diff_configs}).

\section{Additional results}
\label{sec:supp-results}

\paragraph{Perceptually uniform metrics.}
\Cref{tab:supp-pu} reports PU21 metrics for all methods of \cref{tab:matched}.

\begin{table}[t]
  \centering
  \footnotesize
  \setlength{\tabcolsep}{4pt}
  \begin{tabular}{@{}lcc@{}}
    \toprule
    & \multicolumn{2}{c}{HdM-9 / DML-10} \\
    \cmidrule(l){2-3}
    Method & PU-PSNR & PU-SSIM \\
    \midrule
    \textbf{Ours} & \textbf{32.4}/\textbf{36.0} & \textbf{.83}/\textbf{.95} \\
    Ours w/o events & 29.8/32.6 & .80/.93 \\
    TimeLens$\to$SDR2HDR$^\dagger$ & 27.8/31.7 & .79/.92 \\
    TimeLens$\to$DiffHDR$^\dagger$ & 25.1/30.5 & .75/.91 \\
    VDM-EVFI$\to$SDR2HDR$^\dagger$ & 27.8/31.6 & .81/.92 \\
    VDM-EVFI$\to$DiffHDR$^\dagger$ & 25.6/31.4 & .77/.92 \\
    \midrule
    SDR2HDR$^\dagger$~\cite{tedla2026sdr2hdr} & 28.4/32.5 & .81/.93 \\
    DiffHDR$^\dagger$~\cite{yu2026diffhdr} & 25.7/31.9 & .77/.93 \\
    HDRFlow~\cite{xu2024hdrflow} & \textbf{42.6}/\textbf{47.7} & \textbf{.96}/\textbf{.99} \\
    \bottomrule
  \end{tabular}
  \caption{\textbf{PU21 metrics}~\cite{mantiuk2021pu21} for the methods of \cref{tab:matched}, on the same windows and frames. PU-PSNR in dB; $^\dagger$oracle-gain aligned.}
  \label{tab:supp-pu}
\end{table}

\begin{figure*}[t]
  \centering
  \includegraphics[width=\linewidth]{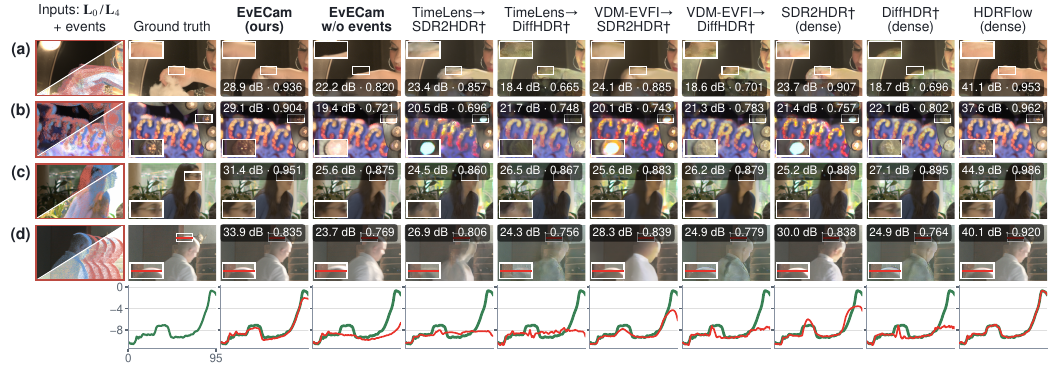}
  \caption{\textbf{All methods of \cref{tab:matched}} on the windows of \cref{fig:qualitative_results}, the same-budget methods and the dense references (SDR2HDR and DiffHDR on all five SDR frames, HDRFlow on all five alternating-exposure frames). Our method outperforms all methods except for HDRFlow, which takes as input dense alternating exposure for all frames. A local cross section for (d) is also visualized. $^\dagger$Oracle-gain aligned.}
  \label{fig:qual_supp}
\end{figure*}

\paragraph{Full qualitative comparison.}
\Cref{fig:qual_supp} shows the remaining cascades and the dense methods on the windows of \cref{fig:qualitative_results}.

\begin{figure*}[t]
  \centering
  \includegraphics[width=\linewidth]{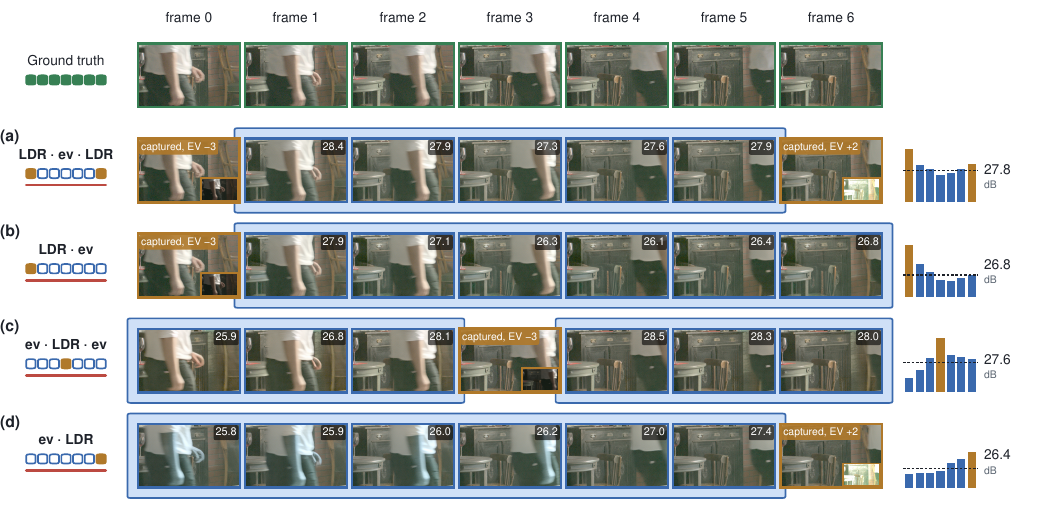}
  \caption{\textbf{Demonstration of different input configurations of EvECam.} Example reconstructions ($\nf = 7$) from the events and keyframes (a)~at the first and last frames, (b)~at the first frame only, (c)~at one interior frame only, and (d)~at the last frame only. The last column shows \psnrmu\ per frame.}
  \label{fig:diff_configs}
\end{figure*}

\paragraph{Input configurations.}
We demonstrate the capability of our model in several various different input configurations in (\cref{fig:diff_configs}).

\section{Real captured data}
\label{sec:supp-real}

\paragraph{Capture system.}
The real sequences were recorded with a custom hybrid camera in which an RGB camera and an event camera view the scene through a beam-splitter (\cref{fig:real}b). The RGB camera is a FLIR Blackfly USB3 with a $24.5$\,MP color sensor ($14.58 \times 12.60$\,mm); the event camera is a Triton~2 with a $0.9$\,MP event sensor ($6.22 \times 3.50$\,mm) and a dynamic range above $120$\,dB. The beam splitter divides the light $70{:}30$ (RGB:event).

\paragraph{Sequences.}
The RGB camera records linear 8-bit frames at $12$\,fps and cycles between three exposures (LOW, MED, HIGH). The event camera delivers one binary ON and one binary OFF frame every $16.7$\,ms ($60$\,fps). The event sensor has a lower resolution than the RGB camera, so the event measurements are then upsampled and registered to the RGB frame in post-processing. \emph{Gesture} is an outdoor scene in which a person enters and gestures; \emph{Lab} is an indoor scene with a slowly moving person.  Two further outdoor sequences are reported in \cref{tab:supp-real}: \emph{Walk}, in which a person walks across the frame and the camera starts to pan near the end, and \emph{Sunny}, recorded in bright sunlight with the camera moving throughout.  We resize a centered $16{:}10$ crop of each frame to $512 \times 320$ and score four windows per sequence, chosen by event activity. Each window has five captures: the model receives the first (LOW) and the last (HIGH) capture and the events between them, and the three captures in between, one at each exposure, are held out for scoring.

\paragraph{Exposure index.}
At test time, each keyframe needs its exposure index $\eidx$ (\cref{tab:indices}), the number of stops between its linear pixel values and the radiance normalized to the window peak. We take the peak $\peakest$ as the 99.9th-percentile luminance of the LOW keyframe, which does not clip, so the LOW keyframe gets $\eidx = \log_2 \peakest$ and a capture with $k$ times its exposure gets $\eidx = \log_2(k\,\peakest)$. We measure $k$ from the captures rather than trusting the nominal exposure times. For example, in a \emph{Gesture} window $\peakest = 0.53$ and HIGH/LOW $= 78$, so the keyframes get $\eidx = \log_2 0.53 = -0.92$ and $\eidx = \log_2(0.53 \cdot 78) = 5.37$. The linear captures are then gamma-encoded ($x^{1/\dgamma}$) before being used as input to the model.

\paragraph{Scoring.}
A held-out capture is compared with our output re-exposed by its own $\eidx$, in gamma-encoded 8-bit code values. (\cref{tab:supp-real}).

\begin{table}[t]
  \centering
  \footnotesize
  \setlength{\tabcolsep}{3.5pt}
  \begin{tabular}{@{}lcccccc@{}}
    \toprule
    & \multicolumn{2}{c}{Held-out HIGH} & \multicolumn{2}{c}{Held-out MED} & \multicolumn{2}{c}{Held-out LOW} \\
    \cmidrule(lr){2-3}\cmidrule(lr){4-5}\cmidrule(l){6-7}
    Sequence & PSNR & Bias & PSNR & Bias & PSNR & Bias \\
    \midrule
    Gesture & 23.15 & $-$0.07 & 21.72 & $-$0.13 & 24.82 & $-$0.52 \\
    Lab & 24.29 & $-$0.29 & 26.00 & $-$0.26 & 30.12 & $-$0.26 \\
    Walk & 22.57 & $-$0.01 & 22.03 & $-$0.08 & 25.18 & $-$0.46 \\
    Sunny & 17.98 & $-$0.23 & 18.62 & $-$0.50 & 24.17 & $-$0.50 \\
    \bottomrule
  \end{tabular}
\caption{\textbf{Real captured data.} For each sequence (rows), we report the PSNR (dB) of each held-out capture against our output re-exposed to its exposure, and bias, the median $\log_2$ ratio of predicted to captured luminance (stops), averaged over four windows per sequence. Only well-exposed pixels are scored.}
  \label{tab:supp-real}
\end{table}

\section{Related methods}
\label{sec:supp-related}
\Cref{tab:capability_matrix} compares the inputs and outputs of a selection of related methods. Only our model combines events, keyframes at different exposures and a generative prior to produce HDR video.

\begin{table}[t]
  \centering
  \footnotesize
  \setlength{\tabcolsep}{2.5pt}
  \providecommand{\mY}{\checkmark}\providecommand{\mN}{{\color{gray!60}--}}
  \providecommand{\capcat}[1]{\multicolumn{7}{@{}l@{}}{\colorbox{gray!15}{\makebox[\dimexpr\linewidth-2\fboxsep\relax][l]{\emph{#1}}}}} %
  \begin{tabular*}{\linewidth}{@{\extracolsep{\fill}}lcccccc@{}}
    \toprule
    Method & Ev. & Exp. & HDR & Vid. & Int. & Gen. \\
    \midrule
    \textbf{Ours} & \mY & \mY & \mY & \mY & \mY & \mY \\
    \midrule
    \capcat{Events and alternating exposures $\rightarrow$ HDR video} \\
    Samra~\etal~\cite{samra2022hybrid} & \mY & \mY & \mY & \mY & \mY & \mN \\
    Spike-RGB~\cite{chang2023spikergb} & \mY$^\ast$ & \mY & \mY & \mY & \mY & \mN \\
    \midrule
    \capcat{Events and exposure brackets $\rightarrow$ HDR image} \\
    Guo~\etal~\cite{guo2024twelvestop} & \mY & \mY & \mY & \mN & \mN & \mY \\
    Messikommer~\etal~\cite{messikommer2022ehdr} & \mY & \mY & \mY & \mN & \mN & \mN \\
    Shaw~\etal~\cite{shaw2022bracketed} & \mY & \mY & \mY & \mN & \mN & \mN \\
    \midrule
    \capcat{Generative, events $\rightarrow$ HDR} \\
    HIVE-Diff (concurrent)~\cite{wang2026hivediff} & \mY & \mN & \mY & \mY & \mY$^\S$ & \mY \\
    HDRev-Diff~\cite{yang2025hdrevdiff} & \mY & \mN & \mY & \mN & \mN & \mY \\
    \midrule
    \capcat{Event-based interpolation (LDR)} \\
    VDM-EVFI~\cite{chen2025repurposing} & \mY & \mN & \mN & \mY & \mY & \mY \\
    Lin~\etal~\cite{lin2026eventdit} & \mY & \mN & \mN & \mY & \mY & \mY \\
    EvDiff~\cite{li2026evdiff} & \mY & \mN & \mN & \mY & \mY & \mY \\
    TimeLens~\cite{tulyakov2021timelens} & \mY & \mN & \mN & \mY & \mY & \mN \\
    \midrule
    \capcat{HDR without events} \\
    HDR-V-Diff~\cite{hdrvdiff2024} & \mN & \mY & \mY & \mY & \mN & \mY \\
    HDRFlow~\cite{xu2024hdrflow} & \mN & \mY & \mY & \mY & \mN & \mN \\
    SDR2HDR~\cite{tedla2026sdr2hdr} & \mN & \mN & \mY & \mY & \mN & \mY \\
    DiffHDR~\cite{yu2026diffhdr} & \mN & \mN & \mY & \mY & \mN & \mY \\
    \bottomrule
  \end{tabular*}
  \caption{\textbf{Capabilities of selected related methods}. Ev.: event input; Exp.: frames at more than one exposure; Vid.: video output; Int.: frames between or after the captures; Gen.: Generative model. $^\ast$Spiking camera instead of an event camera. $^\S$Only forward from a single keyframe.}
  \label{tab:capability_matrix}
\end{table}

\section{Supplementary videos}
\label{sec:supp-videos}
The accompanying videos show (i) exposure sweeps over test windows of HdM-9 and DML-10, where the exposure sweeps from the highlights to the shadows, so that our output, our model retrained without events, the strongest cascade and the ground truth can be compared over the whole dynamic range. (ii) The long video of \cref{fig:long_range_recon}, reconstructed with and without MultiDiffusion, with the window boundaries marked. (iii) One example reconstruction of each real sequence of \cref{fig:real}, with our output re-exposed to each held-out capture and then swept in exposure.
A \textbf{local interactive viewer} is also provided in the supplementary folder as \texttt{interactive\_viewer.html}.

\end{document}